\documentclass[shortbibliography,twocolumn,prl,aps,superscriptaddress,showpacs,amsmath,amssymb,floatfix]{revtex4-2}
\usepackage{bm}
\usepackage{xcolor}
\usepackage{amsfonts}
\usepackage{amsmath}
\usepackage{amssymb}
\usepackage{graphicx}
\usepackage{tabularx}
\usepackage{multirow}
\usepackage{braket}
\usepackage{commath}%
\usepackage{comment}
\usepackage[colorlinks=true, letterpaper=true, pdfstartview=FitV,  linkcolor=blue, citecolor=blue, urlcolor=blue]{hyperref}



\begin{document}

\title{Current Induced Magnetic Octupole in Centrosymmetric Altermagnets}

\author{Wei Du}
\thanks{These authors contributed equally to this work.}
\affiliation{Interdisciplinary Center for Theoretical Physics and Information Sciences (ICTPIS), Fudan University, Shanghai 200433, China}

\author{Xukun Feng}
\thanks{These authors contributed equally to this work.}
\email{xukun$_$feng@fudan.edu.cn}
\affiliation{Interdisciplinary Center for Theoretical Physics and Information Sciences (ICTPIS), Fudan University, Shanghai 200433, China}

\author{Jin Cao}
\affiliation{Research Laboratory for Quantum Materials, Department of Applied Physics, The Hong Kong Polytechnic University, Hong Kong, China}

\author{Qian Niu}
\affiliation{CAS Key Laboratory of Strongly-Coupled Quantum Matter Physics, and Department of Physics,
University of Science and Technology of China, Hefei, Anhui 230026, China}

\author{Shengyuan A. Yang}
\email{shengyuan.yang@polyu.edu.hk}
\affiliation{Research Laboratory for Quantum Materials, Department of Applied Physics, The Hong Kong Polytechnic University, Hong Kong, China}

\author{Cong Xiao}
\email{congxiao@fudan.edu.cn}
\affiliation{Interdisciplinary Center for Theoretical Physics and Information Sciences (ICTPIS), Fudan University, Shanghai 200433, China}

\author{X. C. Xie}
\affiliation{Interdisciplinary Center for Theoretical Physics and Information Sciences (ICTPIS), Fudan University, Shanghai 200433, China}
\affiliation{International Center for Quantum Materials, School of Physics, Peking University, Beijing 100871, China}

\begin{abstract}
Spin magnetic octupole has attracted significant recent attention in altermagnetism, but how to electrically manipulate it remains a critical challenge. Due to the nonlocal nature of octupole,
how to formulate current-induced octupole is a fundamental question in the theory of Bloch electrons. Here, we establish the basic formula for the field-corrected spin octupole moment of a Bloch electron, and reveal the underlying band geometric origin. Based on these results, we propose the theory for nonlinear current-induced octupole in centrosymmetric altermagnets, focusing on the time-reversal-even response from momentum-space dipole of anomalous spin-magnetic-octupole polarizability and the time-reversal-odd effect from momentum-space quadrupole of magnetic octupole moment. Symmetry analysis shows that the effect is allowed in all the magnetic symmetry classes of altermagnets. Combining our theory with first-principles calculations, we predict significant octupole generations in the $d$-wave altermagnet V$_2$Te$_2$O and $g$-wave altermagnet CrSb. Our work adds a new fundamental piece in the theory
of Bloch electrons, lays the foundation for investigating octupole magnetoelectric generation, and opens a new pathway to electrical manipulation of altermagnets.
\end{abstract}

\maketitle

Electric manipulation of spin degree of freedom is the core of spintronics. Up to now, the current induced spin polarization \cite{manchon2019} and the spin Hall effect \cite{sinova2015} have served as the underlying fundamental physical effects, which concern respectively the generation and transport of spin magnetic dipole. On the other hand, recent advances in altermagnetism, a distinct magnetic class from ferromagnetism and antiferromagnetism \cite{Libor2022beyond,Libor2022emerging}, have begun to reveal the significant role of spin magnetic octupole (SMO) \cite{Spaldin2024SMO,Rau2024Landau,Schiff2025Landau-SOC}, garnering intensive experimental attentions \cite{Ye2024Elastocaloric-octupole,Arita2026ROA,Pavlov2026SHG-SMO,Gati2026Elastocaloric-octupole,2026KimuraX-ray}. In particular, the coupling between SMO and the N\'eel vector of altermagnets, in both the absence and presence of spin-orbit coupling \cite{Spaldin2024SMO,Rau2024Landau,Schiff2025Landau-SOC}, makes the SMO a dynamical degree of freedom to mediate electric-current action on the N\'eel vector, opening a new route for controlling the latter. In line with the wisdom of spintronics, one may expect that the current induced SMO and SMO Hall effect will play the fundamental role in this octupole route to electric control of altermagnets. Indeed, the SMO Hall current has very recently been studied in heavy metals \cite{Chen2023multipole,Lee2025SMO-Hall,Lee2025SMO-Hall-PRB}, and proposed to inject into the adjacent altermagnet to exert a torque on the N\'eel vector \cite{Han2026small}. However, the current induced SMO directly in altermagnets has not been studied yet.

Compared to the SMO Hall effect, the current induced SMO does not rely on an additional octupole source material but is instead an inherent property of the altermagnet itself. Because the proposed altermagnets mostly possess centrosymmetric magnetic point groups, the generation of octupole, which has even parity under space inversion, is a nonlinear response dominated at the second order of $E$ field. To formulate such a nonlinear response theory, the basic questions need be solved are: What is the SMO carried by each Bloch electron? What is the electric field induced SMO for each electron? And what is the band geometric origin of the nonlinear SMO generation?

The importance of these questions stands even beyond the field of altermagnetism, and the answers to them will constitute a fundamental piece in the theory of Bloch electron. They are highly challenging because the SMO is a real-space rank-2 multipole of nonlocal nature, which is hard to address in periodic systems and is beyond the capacity of previous Bloch-electron theory \cite{xiao2010,gao2019,dong2020}.

In this work, we propose the theory of nonlinear current induced SMO and solve the above questions. We establish the formula of field induced SMO for a particular Bloch electron, reveal its origin in a new band geometric quantity termed as anomalous SMO polarizability, and elucidate the inherent multipolar recursive structure of this quantity. We propose both the time-reversal-even ($\mathcal{T}$-even) and $\mathcal{T}$-odd SMO responses, focusing on the $\mathcal{T}$-even effect from the momentum-space dipole of the anomalous SMO polarizability and the $\mathcal{T}$-odd effect from the momentum-space quadrupole of the SMO moment. We clarify their symmetry characters, and find they both are allowed in all the magnetic symmetry classes of altermagnets. Combining our theory with first-principles calculations, we predict significant SMO generations in the $d$-wave altermagnet monolayer V$_2$Te$_2$O and $g$-wave altermagnet CrSb. In particular, in the experimentally identified altermagnet CrSb, the conventional dipole route \cite{zelezny2014} through staggered nonlinear spin generation \cite{cao2026electrical} is symmetry forbidden, and the octupole route plays a dominant role in electric controll of the N\'eel vector. Our work establishes a fundamental piece in the theory of Bloch electrons, lays the foundation for octupole-spintronics, and offers a new route to electrical manipulation of altermagnets.


\textcolor{blue}{\textit{Field induced SMO moment.}}
In the absence of $E$ field, the SMO moment carried by a Bloch electron is given by
\begin{eqnarray}\label{SMO moment}
  o^{n}_{ij\ell}(\bm k)=\frac12\text{Re} \braket{W_{n\bm k}|(\hat{\bm r}-\bm r_c)_i (\hat{\bm r}-\bm r_c)_j \hat{s}_\ell|W_{n\bm k}},
\end{eqnarray}
where a Bloch electron is described by a wave packet $\ket{W_{n\bm k}}$ centered at Bloch state $\ket{\psi_{n\bm k}}$, $n$ is the band index, $\bm k$ is the wave vector, and $\bm r_c\equiv \braket{W|\hat{\bm r}|W}$ is the central position of the wave packet. Straightforward evaluation yields~\cite{xiao2021om,xiao2021cs} 
\begin{align}
		o_{ij\ell}^n=\frac{1}{2}{\rm Re}\sum_{n_1\ne n}\sum_{n_2\ne n}\mathcal A_{i}^{nn_1}s_\ell^{n_1n_2}\mathcal A_{j}^{n_2n}-\frac{1}{4}\partial_{i}\partial_{j}s_\ell^n,
\end{align}
where $\mathcal{A}_i^{nn_1}$ is the interband $k$-space Berry connection and $\partial_i \equiv \partial_{k_i}$.

When $E$ field is applied, the electron wave packet is perturbed and the SMO moment should be obtained from
\begin{eqnarray}
\tilde{o}^{n}_{ij\ell}(\bm k)=\frac 12 \text{Re} \braket{\tilde W_{n\bm k}|(\hat{\bm r}-\tilde{\bm r}_c)_i (\hat{\bm r}-\tilde{\bm r}_c)_j \hat{s}_\ell |\tilde W_{n\bm k}}, \label{SMO with E}
\end{eqnarray}
where we use tilde to indicate quantities including $E$ field correction.
To evaluate this expression and acquire clear physical meaning of the outcome, we introduce a nonuniform fictitious Zeeman field $\bm h$, which couples to spin and adds an auxiliary term $\hat{\bm s}\cdot \bm h$ to the Hamiltonian, and perform the variation of the wave packet action with respect to $\bm h$ field \cite{dong2020,xiao2021om,xiao2021cs,xiao2021adiabatic}. This procedure settles the multipolar expansion of spin expectation value on a wave packet, and reveals the structure of $E$-field induced SMO moment (we set $e=\hbar=1$):
\begin{align}
\tilde{o}^{n}_{ij\ell}=o^{n}_{ij\ell}+\Big[\frac{\partial\delta\tilde{\varepsilon}_n}{\partial(\nabla_{ij} h_\ell)} + \bm E \cdot \frac{\partial \bm a^{n}}{\partial(\nabla_{ij} h_\ell)}\Big]\Big|_{h\to0}. \label{SMO with E}
\end{align}
Here, $\bm a$ is the $k$-space Berry connection induced by second order gradient of $\bm h$ field ($\nabla$ denotes spatial derivative), $\delta\tilde{\varepsilon}$ is the electron energy at the order of $E_p\nabla_{ij} h_\ell$, and the auxiliary field $h$ is set to zero at the end of the derivation.
Corresponding to the energy derived and connection derived terms in the brackets of Eq. (\ref{SMO with E}), the field induced SMO can be expressed as (we drop the state labels $n$ and $\bm k$ when the context is clear, and take the limit $h \to 0$)
\begin{equation}
\delta o_{ij\ell} = E_p \mathcal{O}_{p(ij)\ell}, 
\quad \mathcal{O}_{pij\ell}=\mathfrak{E}^{(2)}_{pij\ell}+\Upsilon^{(2)}_{pij\ell},\label{decomposition}
\end{equation}
where $(ij)$ denotes the symmetric part of the tensor with $i$ and $j$, $\delta\tilde{\varepsilon}=\mathfrak{E}^{(2)}_{pij\ell}E_p\nabla_{ij} h_\ell$, and $a_p=\Upsilon_{pij\ell}^{(2)}\nabla_{ij}h_\ell$.

To calculate $\mathfrak{E}^{(2)}$ and $\Upsilon^{(2)}$, we extend the semiclassical theory to the order of $E_p\nabla_{ij} h_\ell$, which is presented in Supplemental Material \cite{supp}. In the following, we elaborate on the results.

First, the result for the connection derived term is 
\begin{widetext}
    \begin{align}
		\Upsilon_{pij\ell}^{(2)}=2{\rm Re}\sum_{n_1\ne n}\Big[\frac{\mathcal A_{p}^{nn_1}o^{n_1n}_{ij\ell}}{\omega_{nn_1}}-\frac{\rm i}{2}\partial_{i} \Big(\frac{\mathcal A_{ p}^{nn_1}q^{n_1n}_{j\ell}}{\omega_{nn_1}}-\frac{\rm i}{2} \partial_{j}\frac{\mathcal A_{ p}^{nn_1}s^{n_1n}_{\ell}}{\omega_{nn_1}}\Big) \Big], \label{2nd gradient-ASP}
\end{align}
\end{widetext}
which exhibits a nice recursive structure: $s^{n_1n}_{\ell}$ is the interband spin moment,
$
    q_{j\ell}^{n_1n}=\overline{q}_{j\ell}^{n_1n}-\sum_{n_2\ne n}\delta_{n_2n_1}\mathfrak{A}_{\ell}^{n_2n}v_j^n
$
mimics the interband spin magnetic quadrupole moment, and
$o_{ij\ell}^{n_1n}= \overline{o}_{ij\ell}^{n_1n} - {\rm i}\sum_{n_2\ne n}\delta_{n_2n_1} \Big(\frac{q^{n_2n}_{j\ell}v_i^n}{\omega_{nn_2}} + \frac{1}{2}\mathfrak{A}_{\ell}^{n_2n}\partial_{i}v_j^n\Big)$
is the interband SMO moment. Here, $\mathfrak{A}_{j}^{nn_1}$ is the $h$-space interband Berry connection, $\overline{q}_{j\ell}^{n_1n}=\sum_{n_2\ne n} s_\ell^{n_1n_2}\mathcal A_{j}^{n_2n}$ is the reduced interband magnetic quadrupole moment, and $\overline{o}_{ij\ell}^{n_1n}=({\rm i}\mathcal D_i^{n_1n}\overline q_{j\ell}^{n_1n} +\sum_{n_2\ne n_1}\mathcal A_i^{n_1n_2}\overline q_{j\ell}^{n_2n})/2.$
is the reduced interband SMO moment, with ${\rm i}\mathcal D_{i}^{n_1n}={\rm i}\partial_{i}+\mathcal A^{n_1}_{i}-\mathcal A^n_{i}$ as the covariant $k$-derivative and $\omega_{nn_1}=\varepsilon_{n}-\varepsilon_{n_1}$. We have also checked that \cite{supp}
\begin{align}
    {\rm Re} (q_{j\ell}^{n_1n})|_{n_1=n} &={\rm Re} (\overline{q}_{j\ell}^{n_1n})|_{n_1=n}=q_{j\ell}^{n}, \notag \\
    {\rm Re} (o_{ij\ell}^{n_1n})|_{n_1=n}& ={\rm Re} (\overline{o}_{ij\ell}^{n_1n})|_{n_1=n}=o_{ij\ell}^{n},
\end{align}
where $q_{j\ell}^{n}$ is the spin magnetic quadrupole moment and $o_{ij\ell}^{n}$ is the SMO moment (\ref{SMO moment}), as their names suggest.

To further elucidate the structure of $\Upsilon^{(2)}$, we note that the nonuniform $h$ field can induce a $k$-space Berry connection in the form of 
\begin{align}
    a_p=\Upsilon^{(0)}_{p\ell} h_\ell + \Upsilon^{(1)}_{pi\ell} \nabla_i h_\ell +\Upsilon^{(2)}_{pij\ell}\nabla_{ij}h_\ell,
\end{align}
up to the second order gradient, where
\begin{alignat}{2}
\Upsilon^{(0)}_{p\ell} &=
2{\rm Re}\,\mathcal{Y}^{(0)}_{p\ell}, \quad
& \mathcal{Y}^{(0)}_{p\ell} &=
\sum_{n_1 \neq n}
\frac{\mathcal A_{p}^{nn_1}s^{n_1n}_{\ell}}
{\omega_{nn_1}}, \\
\Upsilon^{(1)}_{pj\ell} &=
2{\rm Re}\,\mathcal{Y}^{(1)}_{pj\ell}, \quad
& \mathcal{Y}^{(1)}_{pj\ell} &=
\sum_{n_1 \neq n}
\frac{\mathcal A_{p}^{nn_1}q^{n_1n}_{j\ell}}
{\omega_{nn_1}}
-\frac{\rm i}{2}\partial_j\mathcal{Y}^{(0)}_{p\ell},
\notag \\
\Upsilon^{(2)}_{pij\ell} &=
2{\rm Re}\,\mathcal{Y}^{(2)}_{pij\ell}, \quad
& \mathcal{Y}^{(2)}_{pij\ell} &=
\sum_{n_1 \neq n}
\frac{\mathcal A_{p}^{nn_1}o^{n_1n}_{ij\ell}}
{\omega_{nn_1}}
-\frac{\rm i}{2}\partial_i\mathcal{Y}^{(1)}_{pj\ell}. \notag
\end{alignat}
Here, $\Upsilon^{(0)}_{p\ell}$ is the usual ASP \cite{xiao2023}, with $\mathcal{Y}^{(0)}_{p\ell}=-{\rm i} \mathfrak{T}_{k_ph_\ell}$ related to the hybrid quantum geometric tensor $\mathfrak{T}_{k_ph_\ell}$ in $k$-$h$ space \cite{Feng2025Quantum}. Meanwhile, the dipolar and quadrupolar ASPs ($\Upsilon^{(1)}_{pi\ell}$ and $\Upsilon^{(2)}_{pij\ell}$) display a clear two-term recursive structure, where the first term represents a multipolar extension of the hybrid quantum geometric tensor and the second term is the $k$-derivative of the preceding order term.

Second, the energy derived contribution in Eq. (\ref{decomposition}) is
\begin{align}
		\mathfrak{E}^{(2)}_{pij\ell}= v_i^n \mathfrak{D}_{j\ell p} - q_{j\ell}^n G_{ip}, \label{energy correction}
\end{align}
where $G_{ip}$ is the $k$-space Berry connection polarizability (BCP) \cite{Gao2014,lai2021,wang2021,liu2021}, and  
\begin{align}
		\mathfrak{D}_{j\ell p} = & -2 {\rm Im}\sum_{n_1\ne n}(\frac{\mathcal A_{p}^{nn_1}q^{n_1n}_{j\ell}}{\omega_{nn_1}^2}-\frac {\rm i}2\partial_j\frac{\mathcal A_{p}^{nn_1}s_{\ell}^{n_1n}}{\omega^2_{nn_1}})
\end{align}
exhibits a recursive structure similar to the dipolar ASP $\Upsilon^{(1)}$. To understand this result, we recall that the wave-packet energy correction at the order of $E_p \nabla_j h_\ell$ is given by \cite{xiao2021om} $\mathfrak{E}^{(1)}_{pj\ell} E_p \nabla_j h_\ell$ and $\mathfrak{E}^{(1)}_{pj\ell}=v_j^n \mathfrak{G}_{\ell p} - s_{\ell}^n G_{jp}$, where $\mathfrak{G}_{\ell p}$ is the $h$-space BCP \cite{Xiao2022NLSOT}. Comparing $\mathfrak{E}^{(1)}_{pj\ell}$ with $\mathfrak{E}^{(2)}_{pij\ell}$, we see the correspondence $(s_\ell \rightarrow q_{j\ell}, \ \mathfrak{G}_{\ell p} \rightarrow \mathfrak{D}_{j\ell p})$. As such, $\mathfrak{D}$ is a dipolar counterpart of $h$-space BCP.

Third, adding up the connection- and energy-derived terms in Eq. (\ref{decomposition}), we get the anomalous SMO polarizability
\begin{widetext}
    \begin{align}
		\mathcal{O}_{pij\ell}=2{\rm Re}\sum_{n_1\ne n}\Big[\frac{\mathcal A_{p}^{nn_1}\overline{o}^{n_1n}_{ij\ell}}{\omega_{nn_1}}-\frac{\rm i}{2}\partial_{i} \Big(\frac{\mathcal A_{ p}^{nn_1}\overline{q}^{n_1n}_{j\ell}}{\omega_{nn_1}}-\frac{\rm i}{2} \partial_{j}\frac{\mathcal A_{ p}^{nn_1}s^{n_1n}_{\ell}}{\omega_{nn_1}}\Big) \Big] - q_{j\ell}^n G_{ip}. \label{O}
\end{align}
\end{widetext}
Interestingly, the first term displays exactly the same recursive structure as the quadrupolar ASP (\ref{2nd gradient-ASP}), with reduced interband spin multipole moments. Moreover, we show that the anomalous polarizabilities of spin magnetic octupole, quadrupole and dipole moments also exhibit a multipolar recursive structure \cite{supp}, manifesting the inherent consistency of our theory.

\textcolor{blue}{\textit{Nonlinear current driven SMO.}}
The current induced SMO density can be obtained by integrating the magnetic octupole carried by each Bloch electron over the current driven off-equilibrium distribution function $\delta f$:
\begin{equation}
        \delta O_{ij\ell} = \int[d \bm k]\delta f_n(\bm k) \tilde{o}_{ij\ell}^n(\bm k), \label{kinematic SMO}
\end{equation}
where $[d\bm k]=\sum_n d^dk/(2\pi)^d$, and $d$ is the dimension of the system. Inserting
$
    \delta f = \sum_{m=1,2}(\tau E_i\partial_i)^m f_0
$ ($f_0$ is the equilibrium distribution, $\tau$ is the relaxation time) and Eq. (\ref{SMO with E}) into (\ref{kinematic SMO}) gives rise to the magnetic octupole in linear and second order of $E$ field. As we focus on altermagnets, which are usually centrosymmetric \cite{Libor2022beyond}, the linear effect is forbidden. At $E^2$ order, one has
$\delta O_{ij\ell}=\delta O^\text{eve}_{ij\ell}+\delta O^\text{odd}_{ij\ell}$, which contains both $\mathcal{T}$-even and $\mathcal{T}$-odd contributions:
\begin{equation}
     \delta O^\text{eve}_{ij\ell}=\alpha^{pq}_{ij\ell}E_pE_q, \quad 
     \delta O^\text{odd}_{ij\ell}=\beta^{pq}_{ij\ell}E_pE_q.
\end{equation}
Here, the $\mathcal{T}$-even response tensor
\begin{equation}
  \alpha^{pq}_{ij\ell}=-\frac 12 \int[d \bm k]f_0 \Big[ \partial_q \mathcal{O}_{p(ij)\ell} + \partial_p \mathcal{O}_{q(ij)\ell} \Big]
\label{eq_E_octupole}
\end{equation}
quantifies the momentum-space dipole of anomalous SMO polarizability, whereas the $\mathcal{T}$-odd response tensor
\begin{equation}
  \beta^{pq}_{ij\ell}= \int[d \bm k]f_0 \partial_p \partial_q o_{ij\ell} 
\label{eq_E_octupole}
\end{equation}
measures the momentum-space quadrupole of (zero-field) SMO moment

We next analyze the symmetry property of the response tensors. Under magnetic point group operations, $\alpha^{pq}_{ij\ell}$ and $\beta^{pq}_{ij\ell}$ transform as
\begin{align}
\alpha^{p'q'}_{i'j'\ell'} & =\det(R)R_{i'i}R_{j'j}R_{\ell'\ell}R_{p'p}R_{q'q}\alpha^{pq}_{ij\ell}, \notag \\
\beta^{p'q'}_{i'j'\ell'} & = \eta_{T}\det(R)R_{i'i}R_{j'j}R_{\ell'\ell}R_{p'p}R_{q'q}\beta^{pq}_{ij\ell},
\end{align}
where $R$ is the spatial part of a magnetic point symmetry, and $\eta_T=\pm 1$ for non-primed and primed operations.
Symmetry allowed nonzero tensor components are summarized in the Supplemental Material \cite{supp}.
Importantly, we find that both effects are allowed in all the magnetic symmetry classes of altermagnets.

\begin{figure}[pt]
\includegraphics[width=8.5cm]{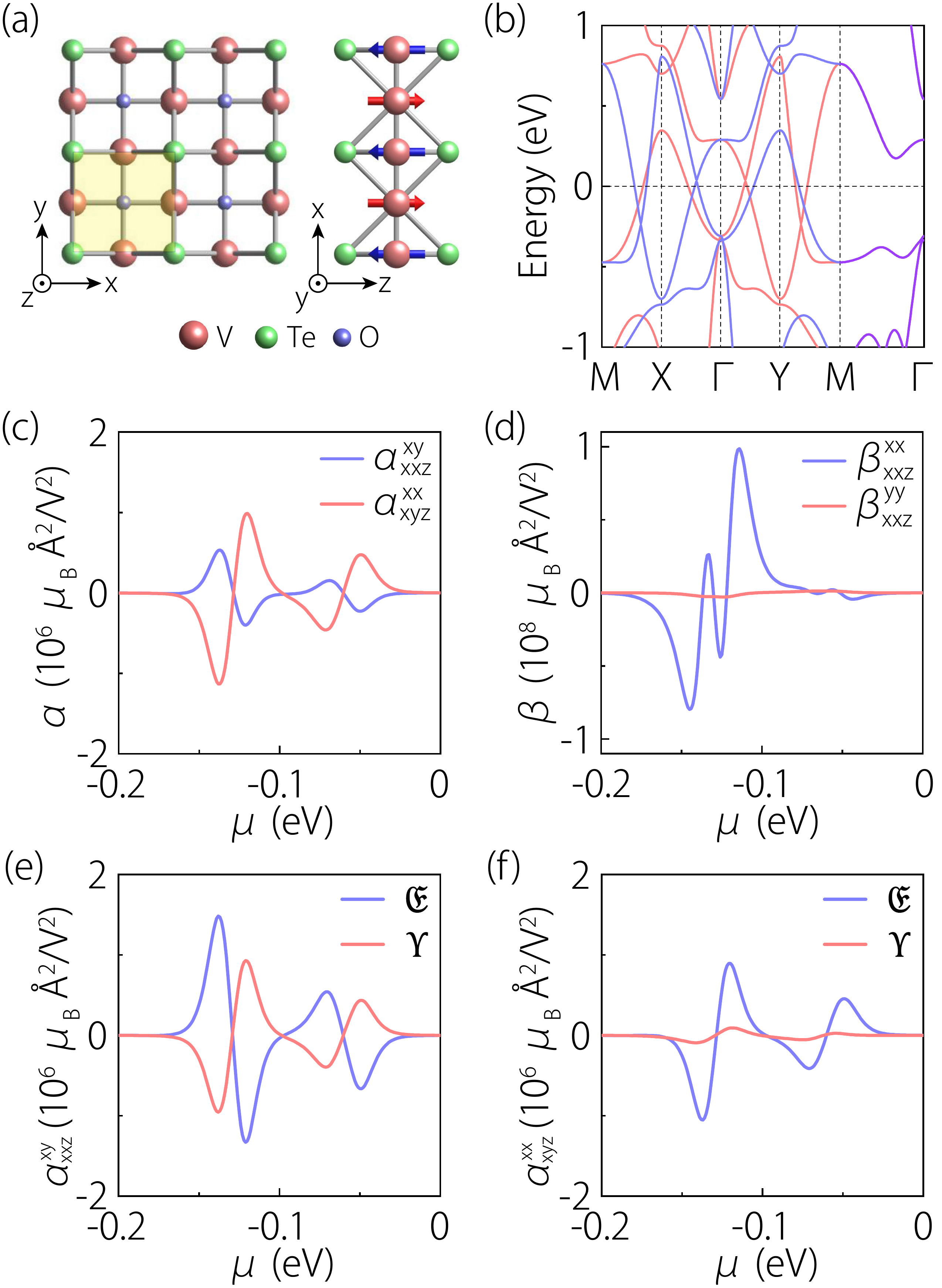}
\caption{(a) The top and side views of crystal and magnetic structures of monolayer V$_2$Te$_2$O. (b) The calculated nonrelativistic band structure. (c) Calculated $\mathcal{T}$-even nonlinear SMO response coefficients $\alpha^{xy}_{xxz}$ and $\alpha^{xx}_{xyz}$ versus chemical potential. (d) The calculated $\mathcal{T}$-odd nonlinear SMO response coefficients $\beta^{xx}_{xxz}$ and $\alpha^{yy}_{xxz}$ versus chemical potential. (e-f) The comparison between connection derived and energy derived terms in (e) $\alpha^{xy}_{xxz}$ and (f) $\alpha^{xx}_{xyz}$. We take $T=50$~K in the calculation. }
\label{figVTO}
\end{figure}

\textcolor{blue}{\textit{A model $d$-wave altermagnet.}}
We first demonstrate the proposed effect in a 2D example -- monolayer V$_2$Te$_2$O~\cite{cui2023giant,liu2025anomalous}, which can be obtained from bulk RbV$_2$Te$_2$O~\cite{zhang2025crystal}. Its crystal and magnetic structures are shown in Fig.~\ref{figVTO}(a).
Monolayer V$_2$Te$_2$O crystallizes in the tetragonal space group $P4/mmm$ and hosts a collinear $d$-wave altermagnetic ground state with magnetic point group $4'/mm'm$.
The nonrelativistic band structure in Fig.~\ref{figVTO}(b) displays the characteristic $k$-dependent spin splitting of a $d$-wave altermagnet.

For the nonlinear SMO response, the magnetic point group symmetry permits two independent $\mathcal{T}$-even response coefficients $\alpha^{xy}_{xxz}=-\alpha^{xy}_{yyz}$ and $\alpha^{xx}_{xyz}=-\alpha^{yy}_{xyz}$.
Accordingly, for an in-plane field $\bm E=E(\cos\theta,\sin\theta,0)$, the induced SMO takes the form of
\begin{align}
    \delta O^\text{eve}_{xyz} & =\alpha^{xx}_{xyz}E^2\cos2\theta, \notag \\ 
\delta O^\text{eve}_{(x^2-y^2)z} & =\alpha^{xy}_{xxz}E^2\sin2\theta.
\end{align}
Both components exhibit twofold angular dependence.
Figure~\ref{figVTO}(c) shows the calculated $\mathcal{T}$-even response coefficients as a function of chemical potential,
which are strongly enhanced in magnitude upon hole doping, reaching $-2.3\times10^5$ and $4.8\times10^5~\mu_B\cdot\text{\AA}^2/\mathrm V^2$ at $\mu=-50$~meV. 
For $E$ field of $1~\mathrm{kV/cm}$ \cite{geller2009,xie2010,song2019}, the induced SMOs reach $-2.3\times10^{-5}~\mu_B$ and $4.8\times10^{-5}~\mu_B$, taking a typical relaxation time of $\tau=50$~fs \cite{ma2019,Gao2023QM}.
The decomposition into connection derived and energy derived contributions, shown in Figs.~\ref{figVTO}(e) and \ref{figVTO}(f), reveals that both contributions are comparable in magnitude and significantly contribute to the response.

As for $\mathcal T$-odd response SMO generation, the symmetry allowed components are $\beta^{xx}_{xxz}=-\beta^{yy}_{yyz}$ and $\beta^{yy}_{xxz}=-\beta^{xx}_{yyz}$, which are displayed in Fig.~\ref{figVTO}(d).
At $\mu=-0.11~\mathrm{eV}$, $\beta^{xx}_{xxz}$ and $\beta^{yy}_{xxz}$ reach respectively $8.0\times10^7$ and $-6.7\times10^5~\mu_B\,\text{\AA}^2/\mathrm{V}^2$.
The induced SMO is 
\begin{align}
    \delta O^\text{odd}_{(x^2-y^2)z}=(\beta^{xx}_{xxz}+\beta^{yy}_{xxz})E^2.
\end{align} 
For $E=1~\mathrm{kV/cm}$, its magnitude reaches approximately $8.0\times10^{-3}~\mu_B$.
The $\mathcal T$-odd response survives even in the nonrelativistic limit, hence can be much larger than the $\mathcal T$-even response, which is triggered by spin-orbit coupling.

\begin{figure}[pt]
\includegraphics[width=8.5cm]{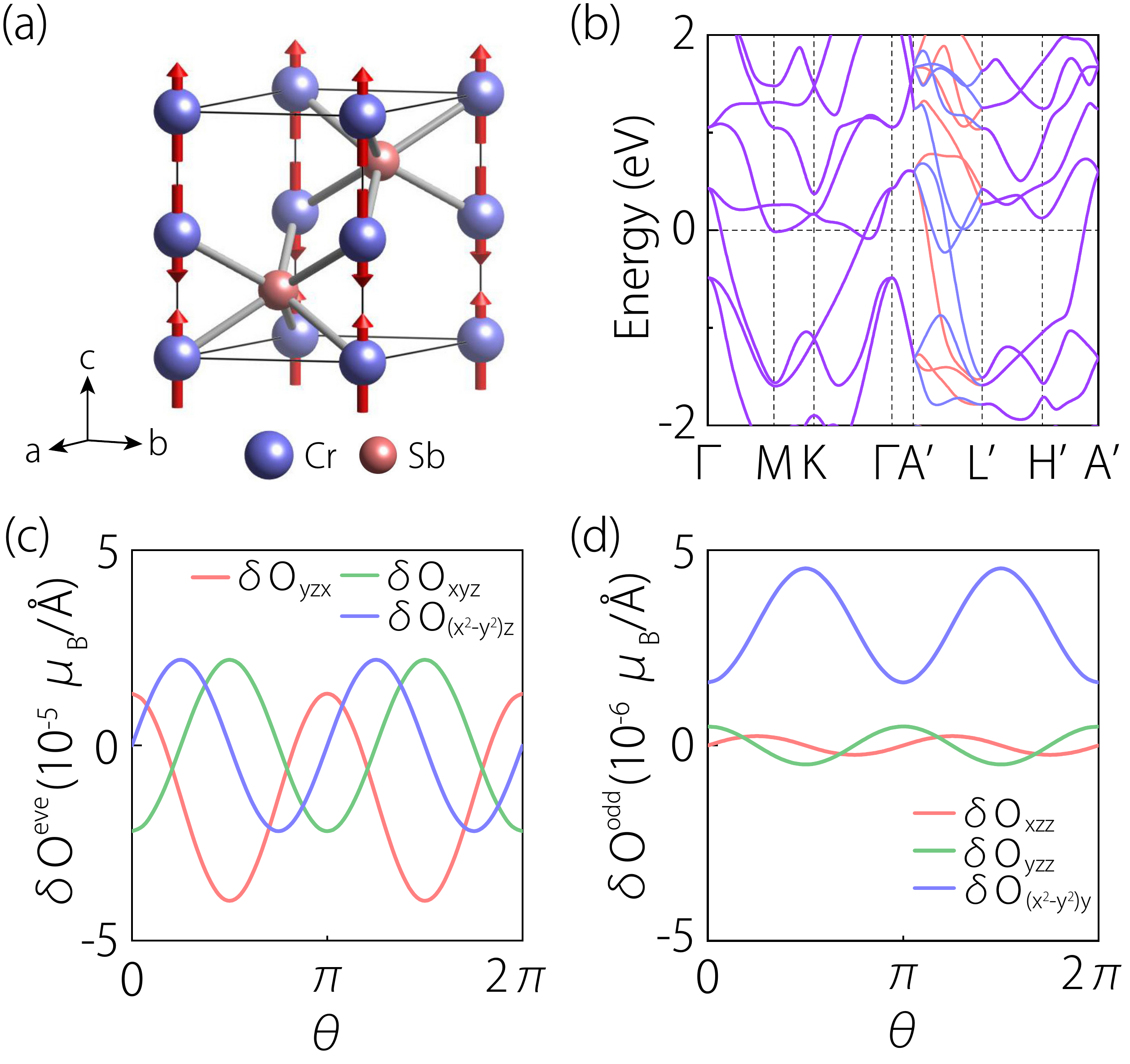}
\caption{(a) Crystal and magnetic structures of CrSb. (b) Calculated nonrelativistic band structure of CrSb. (c-d) The calculated nonlinear (c) $\mathcal T$-even and (d) $\mathcal T$-odd SMO as a function of $E$-field orientation. The calculations are performed at $T=300~\mathrm K$. }
\label{figCrSb}
\end{figure}

\textcolor{blue}{\textit{Application to $g$-wave altermagnet.}}
We next study the SMO generation in CrSb, a $g$-wave altermagnet with N\'eel temperature over 700 K~\cite{reimers2024direct,ding2024large,yang2025three,zhou2025CrSb,long2026CrSb}. 
Its crystal and magnetic structures are shown in Fig.~\ref{figCrSb}(a).
CrSb crystallizes in the hexagonal space group $P6_3/mmc$ and belongs to the spin point group ${}^{2}6/{}^{2}m{}^{2}m{}^{1}m$ in the nonrelativistic limit.
The band structure in Fig.~\ref{figCrSb}(b) displays the corresponding $k$-dependent spin splitting.
With spin-orbit coupling included and the N\'eel vector aligned along the experimentally observed $z$ direction, the magnetic symmetry is described by $6'/m'mm'$. 
This magnetic point group permits equilibrium SMOs satisfying $O_{(x^2-y^2)y}=2O_{xyx}$.

For in-plane field $\bm E=E(\cos\theta,\sin\theta,0)$, the symmetry allowed nonlinear $\mathcal{T}$-even SMO response components are $\delta O^\text{eve}_{xyz}$, $\delta O^\text{eve}_{(x^2-y^2)z}$, $\delta O^\text{eve}_{xzx}$, $\delta O^\text{eve}_{yzx}$, $\delta O^\text{eve}_{xzy}$ and $\delta O^\text{eve}_{yzy}$. The typical angular dependencies are as follows (details of the analysis are presented in Supplemental Material \cite{supp}):
\begin{align}
     (\delta O^\text{eve}_{xyz}, \delta O^\text{eve}_{(x^2-y^2)z})&=\alpha^{xy}_{xxz}E^2(-\cos2\theta,\sin2\theta),\nonumber\\
        \delta O^\text{eve}_{yzx} & = \alpha^{xx}_{yzx}E^2+2\alpha^{xy}_{xzx}E^2\sin^2\theta.
\end{align}
The first two components vary as $\cos 2\theta$ and $\sin 2\theta$, whereas $\delta O^\text{eve}_{yzx}$ contains an angle-independent part in addition to a twofold modulation.
The calculation results for therm are shown in Fig.~\ref{figCrSb}(c).
With the estimated relaxation time $\tau=15~\mathrm{fs}$ from experimental longitudinal resistivity at $T=300~\mathrm K$ \cite{peng2025scaling}, the induced SMOs are of the order of $10^{-5}~\mu_B/\text{\AA}$.

Meanwhile, the symmetry allowed nonlinear $\mathcal{T}$-odd SMO components are $\delta O^\text{odd}_{xzz}$, $\delta O^\text{odd}_{yzz}$, $\delta O^\text{odd}_{(x^2-y^2)x}$, $\delta O^\text{odd}_{zzx}$, $\delta O^\text{odd}_{(x^2-y^2)y}$, $\delta O^\text{odd}_{zzy}$,  $\delta O^\text{odd}_{yxx}$, and $\delta O^\text{odd}_{yxy}$ \cite{supp}. For example,
\begin{align}
\delta O_{(x^2-y^2)y}
=& -\bigl(\beta^{xx}_{yyy}+\beta^{yy}_{yyy}\bigr) E^2 \notag \\
&+(\tfrac12\beta^{yy}_{yyy}-\tfrac 12 \beta^{xx}_{yyy}
+\beta^{yx}_{yyx}) E^2 \cos 2\theta, \notag\\
\bigl(\delta O_{xzz},\delta O_{yzz}\bigr)
=& \,\beta^{xx}_{yzz}E^2\left(\tfrac12\sin 2\theta,\cos 2\theta\right),
\end{align}
which are shown in Fig.~\ref{figCrSb}(d). 
For $E=1~\mathrm{kV/cm}$, the maximum values of these three components are respectively $4.5\times10^{-6}$, $2.4\times10^{-7}$, and $4.8\times10^{-7}~\mu_B/\text{\AA}$.
In contrast to the $d$-wave altermagnet discussed above, both the $\mathcal{T}$-even and $\mathcal{T}$-odd SMO responses in CrSb arise from spin-orbit coupling, and thus can be comparable in magnitude. At room temperature, the $\mathcal{T}$-odd response is suppressed further by the decreasing relaxation time, and the $\mathcal{T}$-even effect is found to be dominant.

The generated SMO can be detected by recently developed experimental techniques, such as x-ray absorption and emission magnetic circular dichroism \cite{Kusunose2026detection,2026KimuraX-ray}, Raman optical activity \cite{Arita2026ROA}, linear magneto-birefringence \cite{Orenstein2026LMB}, electric-quadrupolar optical second harmonic generation \cite{Pavlov2026SHG-SMO}, and elastocaloric effect \cite{Ye2024Elastocaloric-octupole,Gati2026Elastocaloric-octupole}.
It may also be measured through detecting the resulting torque on the N\'eel vector \cite{Schiff2025Landau-SOC}. In CrSb, the conventional dipole route to N\'eel torque through staggered nonlinear spin generation is symmetry forbidden when the electric field is applied in the $xy$ plane \cite{cao2026electrical}, thus the octupole route dominates.

\textcolor{blue}{\textit{Discussion.}} We have derived the $E$ field-corrected SMO moment, which is a fundamental piece in the theory of Bloch electrons and in the theory of octupole magnetoelectric generation, providing a solid foundation for exploring octupole-spintronics. Based on this result, we proposed the nonlinear current induced SMO in centrosymmetric altermagnets, which provides a new route toward electrical manipulation of N\'eel vector in this distinct magnetic material class.

As mentioned, most proposed altermagnets possess centrosymmetric magnetic point groups, thus the leading effect is of $E^2$ order. On the other hand, if inversion breaking altermagnets come into play in future and the linear SMO generation is to be explored, our developed theory here for the field-corrected SMO moment will also play a key role.    

In this work, we have focused on the $\mathcal{T}$-even mechanism from $k$-space dipole of anomalous SMO polarizability and the $\mathcal{T}$-odd mechanism from $k$-space quadrupole of SMO moment. Meanwhile, other current driven mechanisms can also be incorporated into the framework of Eq. (\ref{kinematic SMO}), and our derived field-corrected SMO moment also serves as a basic ingredient. For example, a $\mathcal{T}$-even skew scattering mechanism is from the product of skew scattering distribution function at $E^2$ order \cite{Isobe2020,He2022graphene} and the zero-field SMO moment, whereas a $\mathcal{T}$-odd anomalous skew scattering mechanism \cite{Song2023ASK} comes from the product of skew scattering distribution function at first order of $E$ and the field induced SMO moment. These mechanisms may be pursued by analogy to the nonlinear Hall effect \cite{Huang2025scaling}, which is a promising research direction in future.



\bibliography{ref}
	
\end{document}